\documentclass[aps,prd,twocolumn,nofootinbib,floatfix,10pt]{revtex4-2}
\usepackage[T1]{fontenc}
\usepackage{lmodern}
\usepackage{amsmath,amssymb,bm,graphicx,booktabs,xcolor}
\usepackage{amsthm}
\newtheorem{proposition}{Proposition}
\usepackage[colorlinks=true,linkcolor=blue!60!black,citecolor=blue!60!black,urlcolor=blue!60!black]{hyperref}
\newcommand{\dd}{\mathrm{d}}
\newcommand{\BL}{\mathrm{BL}}
\newcommand{\D}{\mathrm{disk}}
\newcommand{\md}{\dot M}
\newcommand{\J}{\mathcal J}
\newcommand{\E}{\mathcal E}
\newcommand{\C}{\Lambda}
\begin{document}
\title{Relativistic viscous shear and heat conduction in neutron-star boundary layers: Killing-flux formulation and benchmarks}
\author{Ani Gelekva}
\email{aghel22@freeuni.edu.ge}
\affiliation{School of Physics, Free University of Tbilisi, Tbilisi 0183, Georgia}
\affiliation{Ilia State University, Tbilisi 0162, Georgia}
\date{December 11, 2026}
\begin{abstract}
A covariant formulation of viscous shear and radial heat transport is developed for the equatorial boundary layer of a weakly magnetized, non-rotating neutron star in Schwarzschild spacetime. The radial Killing fluxes of energy and angular momentum are written for finite inflow with the complete Eckart heat vector. Since at fixed radius only rotation confines the gas toward the equator, the scale height diverges as the angular velocity vanishes, and a thin one-zone description fails next to the star. A reduced finite-inflow problem with $\alpha$ viscosity is solved with the complete radial momentum balance. The determinant of its derivative system is obtained in closed form and vanishes only for zero inflow, so that no sonic condition arises, and the relativistic solution reduces to the Newtonian one with corrections linear in the compactness. With an isotropic viscosity the normal viscous stresses reduce the computed width by about one third. The relativistic layer is hotter for all closures and surface thermal conditions tested, whereas the sign of the width difference depends on the surface condition.
\end{abstract}
\maketitle
\section{Introduction}
When an accretion disk reaches the surface of a slowly rotating star, the accreting gas must lose part of its angular momentum and orbital energy before settling onto the star. In the Newtonian limit, for a cold disk extending to a non-rotating surface with negligible interface torque, the energy released in the boundary layer is $GM\md/(2R)$, equal to that released in the disk \cite{LyndenBellPringle1974}. For a neutron star, however, orbital velocities are sufficiently large that both relativistic kinematics and the gravitational redshift affect the energetics of this transition.

The radial structure of accretion disk boundary layers has been examined numerically for white dwarfs \cite{PophamNarayan1995} and neutron stars \cite{PophamSunyaev2001}. The latter solutions, although Newtonian, describe the influence of radiation pressure, advection and radiative transport. An alternative description, in which matter spreads over the surface, was developed in Ref.~\cite{InogamovSunyaev1999}; two-dimensional hydrodynamical models were investigated in Ref.~\cite{Babkovskaia2008}. More recently, a radiation-pressure-dominated analytical model including radial radiative diffusion and advection was developed in Ref.~\cite{BisnovatyiKogan2025}.

In general relativity the boundary-layer luminosity of a weakly magnetized neutron star exceeds that of the disk \cite{SunyaevShakura1986}, and the energy released in the disk and at the stellar surface has been calculated for rapidly rotating stars \cite{ThampanDatta1998,SibgatullinSunyaev2000}. The Killing-current formulation of relativistic thin disks is established in Refs.~\cite{PageThorne1974,AbramowiczFragile2013}. General-relativistic radiation-magnetohydrodynamical simulations of super-Eddington accretion onto a non-rotating, non-magnetized neutron star, in which the stellar surface is represented by a reflective inner boundary, also exhibit a transition layer, although with a different transport description and in a different luminosity regime \cite{Abarca2018}. The present formulation has a narrower purpose, which is to examine how the shear stress and the radial heat flux are coupled through the energy and angular-momentum balances.

Stationary relativistic shear flows between parallel plates were analyzed in Ref.~\cite{Rogava1996} without heat flux and in Ref.~\cite{GranikChapline1996} with Eckart heat conduction; for planar Couette flow it was shown in Ref.~\cite{Gavassino2026} that a vanishing heat flux leaves the energy equation unsatisfied. The present work extends the author's earlier analysis of special-relativistic Taylor--Couette flow between coaxial rotating cylinders in flat spacetime \cite{Paper1}. There it was shown that the zero-heat-flux approximation, in which the shear enters the angular-velocity equation with the factor $\gamma^3$, violates the energy equation by the local viscous heating rate divided by $\gamma$; a stationary state would then require a local external sink that not only removes energy but also exerts an azimuthal force on the fluid. When the problem is instead formulated in the Eckart frame with a radial heat flux, heat carries momentum, and the angular-momentum balance contains $\gamma$ instead of $\gamma^3$ together with a term proportional to the conserved energy flux. An exact integral of the temperature equation showed that the flow is independent of the thermal conductivity when the ratio of the wall temperatures is fixed by the centripetal term of Eckart's law, a condition that reduces to equal wall temperatures in planar flow and to the Tolman--Ehrenfest relation in rigid rotation. For a radius ratio of $2$, a resting outer cylinder and an inner wall speed of $0.9c$, the torque exceeds its classical value by a factor of $4.89$ in the zero-heat-flux model and of $2.71$ in the conductivity-independent heat-conducting solution \cite{Paper1}.

Two properties of that formulation are central here: heat transport modifies the angular-momentum equation because heat carries momentum in the Eckart frame, and the four-acceleration enters the constitutive equation for heat conduction. Both properties persist when the background is curved, although the two radial fluxes are no longer constants in the presence of surface radiation. The following sections establish their form. Relative to Ref.~\cite{Paper1}, the main extensions are (i) the Killing fluxes with finite inflow and the full Eckart heat vector, including the orthogonality of the heat flux to the four-velocity (Sec.~\ref{sec:model}); (ii) the vertical scale height at fixed radius for arbitrary rotation and its divergence as $\Omega\to0$; and (iii) a reduced finite-inflow solution that retains the complete radial momentum balance, with a nonsingular derivative system and a formal Newtonian limit (Sec.~\ref{sec:inflow}). The circular-flow reduction (Sec.~\ref{sec:circular}) is the Schwarzschild counterpart of the flat-space result of Ref.~\cite{Paper1}, and the cold-orbit budget (Sec.~\ref{sec:budget}) reproduces known results \cite{SunyaevShakura1986,ThampanDatta1998,SibgatullinSunyaev2000}; both serve as consistency checks of the formulation. A fully self-consistent accreting solution, with variable height and a stellar thermal boundary condition, remains open.

The metric signature $(-,+,+,+)$ and units $G=c=1$ are used, except where dimensions are restored. $T$ denotes temperature, $T^{\mu\nu}$ the stress-energy tensor, and primes radial derivatives.

\section{Physical model}
\label{sec:model}
\subsection{Geometry and kinematics}
The exterior of a spherical, non-rotating star of mass $M$ and radius $R>2M$ is described by
\begin{equation}
\begin{aligned}\dd s^2&=-f\dd t^2+f^{-1}\dd r^2\\ &\quad+r^2(\dd\vartheta^2+\sin^2\vartheta\dd\phi^2),\quad f=1-2M/r.\end{aligned}
\label{metric}
\end{equation}
Except in Sec.~\ref{sec:budget}, where the case $R<6M$ is also considered, $R>6M$ is assumed, so that circular orbits are stable down to the surface. The disk is assumed to be stationary, axisymmetric, and weakly magnetized. At its equatorial plane, let $u=U^r$, $b=U^t$, and $d=U^\phi=\Omega b$. Normalization gives
\begin{equation}
b=\left(\frac{1+u^2/f}{f-r^2\Omega^2}\right)^{1/2},\qquad \gamma=\sqrt f\,b.
\label{ut}
\end{equation}
The velocities measured by a static orthonormal observer are $v_{\hat r}=u/(fb)$ and $v_{\hat\phi}=r\Omega/\sqrt f$. Consequently, $\gamma=(1-v_{\hat r}^2-v_{\hat\phi}^2)^{-1/2}$. The flow is timelike only when $f-r^2\Omega^2>0$.

For the local equatorial ansatz with $U^\vartheta=0$ and no angular dependence of the components, the expansion $\theta=\nabla_\mu U^\mu$ is $u'+2u/r$. In a variable-height disk the expansion would in general contain a vertical velocity gradient as well. The nonzero acceleration components on the equator are
\begin{align}
a^t&=ub'+\frac{f'}{f}ub,\\
a^r&=uu'+\frac{ff'}{2}b^2-\frac{f'}{2f}u^2-frd^2,\\
a^\phi&=ud'+2ud/r.
\label{acc}
\end{align}
The spatial projector is $h^{\mu\nu}=g^{\mu\nu}+U^\mu U^\nu$. For zero bulk viscosity, the shear tensor and viscous stress are
\begin{align}
\sigma^{\mu\nu}&=\nabla^{(\mu}U^{\nu)}+U^{(\mu}a^{\nu)}-\tfrac13\theta h^{\mu\nu},\\
\pi^{\mu\nu}&=-2\eta\sigma^{\mu\nu}.
\end{align}
The two contravariant radial components that enter the Killing fluxes are
\begin{align}
\sigma^{r\phi}&=\tfrac12(fd'+ua^\phi+da^r)-\tfrac13\theta ud,\\
\sigma^{rt}&=\tfrac12(fb'+ua^t+ba^r)-\tfrac13\theta ub.
\label{shear_general}
\end{align}
These expressions retain the inflow terms, so that circular motion is not assumed at the outset (Proposition~\ref{prop:kin}, Appendix~\ref{app:proofs}).

\subsection{Constitutive equations}
In the Eckart frame the rest-mass current is $\rho U^\mu$, and the stress-energy tensor is
\begin{equation}
T^{\mu\nu}=wU^\mu U^\nu+Pg^{\mu\nu}+\pi^{\mu\nu}+U^\mu q^\nu+q^\mu U^\nu,
\label{tensor}
\end{equation}
where $w=e+P$ and $e$ includes rest energy. The first-order heat law \cite{Eckart1940} is
\begin{equation}
q^\mu=-\kappa(h^{\mu\nu}\partial_\nu T+Ta^\mu),\qquad q^\mu U_\mu=0.
\label{heat}
\end{equation}
With $T=T(r)$ on the equator, its radial component becomes
\begin{equation}
q^r=-\kappa[(f+u^2)T'+Ta^r].
\label{qr}
\end{equation}
The other components are $q^t=-\kappa(ubT'+Ta^t)$ and $q^\phi=-\kappa(udT'+Ta^\phi)$, so that setting $q^t=q^\phi=0$ while retaining a finite inflow is not generally consistent with orthogonality.

A possible one-zone thermodynamic closure for a fully ionized gas in local thermodynamic equilibrium is, in physical units,
\begin{align}
P&=P_g+P_r,\quad P_g=\rho k_BT/(\mu m_p),\quad P_r=a_{\rm rad}T^4/3,\\
e&=\rho c^2+\tfrac32 P_g+3P_r,\\
\kappa&=\frac{4a_{\rm rad}cT^3}{3\kappa_R\rho},\quad \eta=\alpha\frac{w}{c^2}c_s\ell.
\label{closure}
\end{align}
Here $c_s$ is a specified sound speed (e.g., the adiabatic sound speed), $\kappa_R$ a Rosseland opacity and $\ell$ the turbulent mixing length. A candidate prescription is $\ell^{-2}=H^{-2}+|\partial_{\hat r}\ln P|^2$, reducing to $H$ in a slowly varying disk and limiting the viscosity when the radial pressure scale is short. It must be tested against a constant-$\alpha c_sH$ prescription. Scattering opacity alone is not sufficient to establish thermal equilibrium; a true absorption opacity and effective optical depth must be evaluated before Eq.~\eqref{closure} is used for an astrophysical temperature prediction.

\section{Conservation laws}
\subsection{Height-integrated Killing balances}
For matter plus trapped radiation described by Eq.~\eqref{tensor}, approximate the net escaping radiation as isotropic in the comoving frame in its tangential and radial momentum moments. Its net four-force is then $-\C U^\nu$, where $\C\geq0$ is the energy loss per unit proper volume and proper time. The matter-plus-trapped-radiation system satisfies
\begin{equation}
\nabla_\mu(\rho U^\mu)=0,\qquad \nabla_\mu T^{\mu\nu}=-\C U^\nu.
\label{cons}
\end{equation}
This treatment excludes irradiation and return of radiation. The total stress tensor including escaping photons would be conserved. Define $A=4\pi rH$ to leading order in $H/r$, $\Sigma=2H\rho$, and the outward Killing fluxes
\begin{align}
\md&=-A\rho u=-2\pi r\Sigma u>0,\\
\J&=A T^r{}_{\phi},\qquad \E=-A T^r{}_t.
\end{align}
For no mass leakage and surface cooling $F$ per face, with $\C\simeq F/H$ in a one-zone description, the vertically integrated balances are
\begin{align}
\J'&=-4\pi r F L,\quad L=U_\phi,\\
\E'&=-4\pi r F E,\quad E=-U_t.
\label{killing}
\end{align}
They follow from the divergence of $T^\mu{}_\nu\xi^\nu$ for each Killing vector $\xi=\partial_t,\partial_\phi$, including the escaping radiation flux through the disk faces. Here $E$ and $L$ are the instantaneous specific Killing energy and angular momentum of the fluid motion, which in general differ from their geodesic values. Explicitly,
\begin{align}
\J/A &=wuL-2\eta\sigma^r{}_{\phi}+u q_\phi+q^rL,\\
\E/A &=wuE+2\eta\sigma^r{}_t-u q_t+q^r E.
\label{fluxes}
\end{align}
In the flat, circular limit $\J$ reduces, up to the geometric factor $4\pi H$, to the angular-momentum flux $K_L=r^3T^{r\phi}$ of Ref.~\cite{Paper1}. The enthalpy terms contain rest mass. Subtracting the constant rest-mass flux is convenient for numerical conditioning. Neither $\E$ nor $\J$ is constant when $F\ne0$, and the candidate eigenparameters are therefore their boundary values.

\subsection{Radial momentum and thermal balance}
Projection of Eq.~\eqref{cons} perpendicular to $U^\mu$ gives the local momentum equation
\begin{align}
w a^\lambda+h^{\lambda\nu}\partial_\nu P
 &+h^\lambda{}_\nu\nabla_\mu\pi^{\mu\nu}\notag\\
 &+h^\lambda{}_\nu U^\mu\nabla_\mu q^\nu
 +\theta q^\lambda+q^\mu\nabla_\mu U^\lambda=0.
\label{mom}
\end{align}
The radiative source parallel to $U^\mu$ does not exert a force in the fluid rest frame. The radial component of Eq.~\eqref{mom} determines the pressure-supported departure from a circular geodesic. In the slow-inflow circular limit, the nondissipative part gives $P'=-w a_r$ with $a_r=(M/r^2-r\Omega^2)/(f-r^2\Omega^2)$.

The projection along $U^\mu$, with the first law and mass conservation, gives
\begin{equation}
\rho T U^\mu\partial_\mu s=\Phi-\C-\nabla_\mu q^\mu-q^\mu a_\mu,
\quad \Phi=2\eta\sigma_{\mu\nu}\sigma^{\mu\nu}.
\label{thermal}
\end{equation}
Here $s$ is specific entropy. The term $q^\mu a_\mu$ is distinct from the divergence of the heat flux. In the Newtonian thin-disk limit, the corresponding one-zone entropy equation, neglecting relativistic acceleration terms, is
\begin{equation}
-\md T s'=A\Phi-4\pi rF-(Aq_r)'.
\label{newton_energy}
\end{equation}
Since the entropy equation is a projection of the stress-energy conservation equations, it is not independent once all components have been imposed. In particular, imposing both Killing equations, radial momentum and a separately discretized energy projection as independent equations can overdetermine the numerical problem; the redundant projection provides a residual check.

For a symmetric optically thick gray slab a provisional cooling closure is $F\simeq 2a_{\rm rad}cT^4/(3\kappa_R\Sigma)$, using a midplane optical depth $\kappa_R\Sigma/2$ and neglecting the surface temperature. Its coefficient is sensitive to the vertical dissipation profile. The vertical structure follows from the $\vartheta$ component of Eq.~\eqref{mom}. For $U^\vartheta=0$ and an angular velocity that is even about the equator, so that $\partial_\vartheta\Omega=0$ there, the acceleration is $a^\vartheta=\Gamma^\vartheta_{\phi\phi}(U^\phi)^2=-\sin\vartheta\cos\vartheta\,b^2\Omega^2$, exactly, because $g_{tt}$ and $g_{rr}$ do not depend on $\vartheta$. Neglecting vertical viscous and heat-flux terms, $w a_\vartheta+\partial_\vartheta P=0$. With the proper height $z=r(\pi/2-\vartheta)$ at fixed $r$, this gives $\partial_z P=-w b^2\Omega^2 z+O(z^2)$, and hence the scale height (Proposition~\ref{prop:height})
\begin{equation}
H_\vartheta=\frac{\sqrt{P/w}}{b\,\Omega}.
\label{height}
\end{equation}
For $\Omega=\Omega_K=\sqrt{M/r^3}$ this reduces to the near-Keplerian estimate $\sqrt{P/w}/(b_K\Omega_K)$; the relativistic vertical equilibrium of thin and slim disks is treated in general form in Ref.~\cite{AbramowiczLanzaPercival1997}. For sub-Keplerian rotation $H_\vartheta$ exceeds the Keplerian value, and it diverges as $\Omega\to0$: on a sphere of fixed $r$ the gravitational force has no tangential component, so that only rotation confines the gas toward the equator. The thin one-zone description therefore fails where $b\Omega r$ becomes comparable to the sound speed, that is, in the slowly rotating part of the layer adjacent to the star, where accreted matter is expected to spread over the stellar surface \cite{InogamovSunyaev1999}. The commonly used height at fixed cylindrical radius, $\sqrt{P/w}/(b\Omega_K)$, agrees with Eq.~\eqref{height} only near Keplerian rotation; when the radial pressure scale is short, the radial pressure gradient contributes to the vertical balance at fixed cylindrical radius. A consistent variable-height reduction requires the vertical velocity and its contribution to $\theta$, the height-integrated radial stress, and surface terms. These have not been solved here.

\section{Exact circular-flow reduction}
\label{sec:circular}
\subsection{Shear and heat coupling}
For $u=0$, $b=(f-r^2\Omega^2)^{-1/2}$ and $a^\mu$ has only a radial component. Substitution in Eq.~\eqref{shear_general} gives
\begin{align}
a_r&=b^2(M/r^2-r\Omega^2),\\
\sigma^{r\phi}&=\tfrac12 f^2b^3\Omega'=\tfrac12\sqrt f\,\gamma^3\Omega',\\
\sigma^{rt}&=\frac{r^2\Omega}{f}\sigma^{r\phi},\\
\Phi&=\eta r^2\gamma^4(\Omega')^2.
\label{circular}
\end{align}
Only the radial heat component survives, $q^r=-\kappa f(T'+Ta_r)$. The two fluxes are consequently
\begin{align}
\J/A&=-\eta r^2 f^2b^3\Omega'+r^2\Omega bq^r,\\
\E/A&=-\eta r^2 f^2b^3\Omega\Omega'+fbq^r.
\end{align}
Eliminating $q^r$ or $\Omega'$ gives the two relations
\begin{align}
\Omega'&=\frac{(r^2\Omega/f)\E-\J}{A\eta r^2fb},\label{ode_o}\\
q^r&=\frac{b}{A}(\E-\Omega\J).\label{ode_q}
\end{align}
Although the shear contains the factor $\gamma^3$, the coefficient of $\Omega'$ in the reduced angular equation contains only $fb=\sqrt f\gamma$. The heat contribution therefore cannot generally be included in the thermal equation alone. This is the Schwarzschild counterpart of the flux elimination in Ref.~\cite{Paper1}; the proof is given in Proposition~\ref{prop:circ}. The equation for temperature is $T'=-q^r/(\kappa f)-Ta_r$. Together with the two Killing balances, these form a first-order circular-flow system for $(\Omega,T,\J,\E)$ for prescribed $A$, $\eta$, $\kappa$ and cooling.

Unlike the flat-space centripetal term, the acceleration changes sign at the geodesic angular velocity. A sub-Keplerian circular flow has $a_r>0$; a super-Keplerian flow has $a_r<0$. For $\Omega=0$, the condition of vanishing heat flux gives
\begin{equation}
T'+\frac{f'}{2f}T=0\quad\Longrightarrow\quad T\sqrt f=\mathrm{const.},
\end{equation}
which is the Tolman--Ehrenfest equilibrium relation \cite{TolmanEhrenfest1930} (Proposition~\ref{prop:tolman}). For an arbitrary differential rotation law the analogous condition is $T\exp(\int a_r\dd r)=\mathrm{const.}$, which expresses only the absence of a radial heat flux and does not imply global equilibrium of a sheared fluid. In particular, the surface temperature or heat flux of an accreting star is not fixed by the Tolman law.

\subsection{Zero radial heat flux with cooling}
Setting $q^r=0$ implies $\E=\Omega\J$. Differentiating this relation and using Eq.~\eqref{killing} yields
\begin{equation}
\Omega'\J=-A\C(E-\Omega L)=-A\C/b.
\end{equation}
Using the purely viscous angular flux then gives $\C=\Phi$ (Proposition~\ref{prop:zeroq}). Thus, in contrast to a closed annulus without heat loss, the zero-radial-heat-flux circular model is energetically consistent if a local cooling sink exactly balances the dissipation. Without cooling, a nontrivial stationary circular shearing flow with $q^r=0$ cannot satisfy both balances. At finite inflow, advection adds a further energy-transport channel, and the simple identity $\C=\Phi$ no longer holds. This cooled flow differs from the zero-heat-flux model of Ref.~\cite{Paper1} supplemented by a local sink. The sink $-\C U^\nu$ is isotropic in the rest frame and therefore also removes angular momentum, $\J'=-A\C L$, whereas the source required by the zero-heat-flux model of Ref.~\cite{Paper1} leaves the angular-momentum flux constant; the two velocity profiles accordingly differ.

\section{Cold-orbit luminosity benchmark}
\label{sec:budget}
\subsection{Analytical energy release}
Consider a cold disk with a vanishing interface torque at $R$ and circular geodesic motion down to $R$. In the idealized limit of a cold, non-rotating absorbing surface, with all released energy escaping and no external work, the energies at the disk edge and surface are
\begin{equation}
E_K(R)=\frac{1-2C}{\sqrt{1-3C}},\quad E_*=\sqrt{1-2C},\quad C=\frac{GM}{Rc^2}.
\end{equation}
They give the familiar relativistic energy budget \cite{SunyaevShakura1986,ThampanDatta1998,SibgatullinSunyaev2000},
\begin{align}
\epsilon_{\D}&=1-E_K(R),\qquad \epsilon_{\BL}=E_K(R)-E_*,\\
L_i&=\epsilon_i\md c^2,\quad \frac{L_{\BL}}{L_{\D}}=\frac{E_K-E_*}{1-E_K}.
\label{eff}
\end{align}
The specific energy of a circular orbit also satisfies $E_K=\sqrt f\,\gamma_K$, where the local orbital velocity is $v_K/c=\sqrt{C/(1-2C)}$. Thus the boundary-layer energy release factors into a local relativistic kinetic energy and a gravitational redshift: $\epsilon_{\BL}=\sqrt{1-2C}(\gamma_K-1)$. Although this factorization is exact for the stated endpoint conditions, it does not define an invariant additive decomposition into special- and general-relativistic contributions. A flat-space flow in an imposed Newtonian potential would require its own force and energy prescriptions before such a comparison could be defined.

Expanding for $C\ll1$ gives $\epsilon_{\D}=C/2-3C^2/8+O(C^3)$ and $\epsilon_{\BL}=C/2+7C^2/8+O(C^3)$, hence $L_{\BL}/L_{\D}=1+5C/2+O(C^2)$. For every $0<C<1/6$, moreover, $\epsilon_{\BL}-\epsilon_{\D}>C^2/2$, so the layer always outshines the disk (Proposition~\ref{prop:budget}). The disk and layer each release half the energy in the Newtonian limit. The fraction of the total luminosity released in the layer is $\epsilon_{\BL}/(\epsilon_{\BL}+\epsilon_{\D})$, which should be distinguished from the luminosity ratio.

\begin{figure}[t]
\includegraphics[width=\columnwidth]{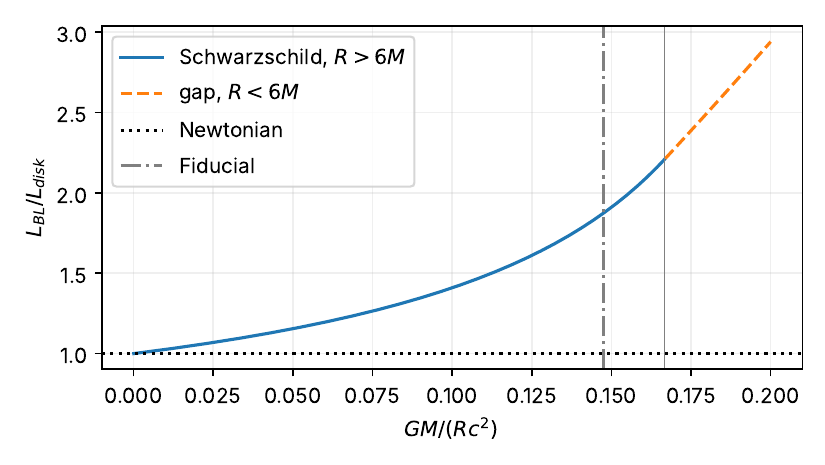}
\caption{Cold-orbit luminosity ratio, assuming no interface torque, retained heat, or photon capture. The solid curve assumes $R>6M$; the dashed curve assumes free fall from the marginally stable orbit for $R<6M$. The vertical solid line marks $R=6M$ and the dash-dotted line the fiducial compactness.}
\label{fig:budget}
\end{figure}

For $M=1.4M_\odot$, $R=14$ km, $C=0.1476625$, the ISCO is at $12.40$ km and $v_K=0.45776c$. The condition $R>6M$ is not guaranteed for observed neutron stars: pulse-profile modelling of PSR J0030+0451 gives radii of $12.71^{+1.14}_{-1.19}$ km for $1.34^{+0.15}_{-0.16}M_\odot$ \cite{Riley2019} and $13.02^{+1.24}_{-1.06}$ km for $1.44^{+0.15}_{-0.14}M_\odot$ \cite{Miller2019}, close to the corresponding values of $6GM/c^2$ ($11.87$ and $12.76$ km). For $R<6M$ the disk terminates at the marginally stable orbit rather than at the surface \cite{KluzniakWagoner1985}. If the gas then falls freely and releases its remaining kinetic energy at the surface, the endpoint energy of the disk is replaced by $E_{\rm ms}=\sqrt{8/9}$, so that $\epsilon_{\D}=1-\sqrt{8/9}=0.057191$ and $\epsilon_{\BL}=\sqrt{8/9}-\sqrt{1-2C}$; the angular momentum of the infalling gas is then deposited in the star. The efficiencies and luminosity fraction follow from Eq.~\eqref{eff} and are listed in Table~\ref{tab:budget} for $R=14$, $13$ and $12.5$ km, all outside the ISCO, and for $R=12$ km, which lies inside it. Figure~\ref{fig:budget} shows the dependence of the ratio on compactness on both sides of $R=6M$. Between $14$ and $12.5$ km the ratio increases from $1.876$ to $2.182$, so that the stellar radius is at least as important as the choice between Newtonian and relativistic energetics.
\begin{table*}[t]
\caption{Cold-orbit benchmark for $M=1.4M_\odot$. Efficiencies are normalized by $\md c^2$. The Newtonian column uses $R=14$ km. The $12$ km column lies inside the ISCO ($12.40$ km) and assumes free fall from the marginally stable orbit.}
\label{tab:budget}
\begin{ruledtabular}\begin{tabular}{lccccc}
&Newt.&\multicolumn{4}{c}{Schwarzschild}\\
$R$ (km)&14&14&13&12.5&12\\\hline
$C$&0.147663&0.147663&0.159021&0.165382&0.172273\\
$\epsilon_{\D}$&0.073831&0.055817&0.056954&0.057184&0.057191\\
$\epsilon_{\BL}$&0.073831&0.104734&0.117239&0.124748&0.133208\\
$L_{\BL}/L_{\D}$&1&1.876402&2.058488&2.181511&2.329176\\
Layer fraction&0.500000&0.652343&0.673041&0.685684&0.699625\\
\end{tabular}\end{ruledtabular}
\end{table*}

These numbers serve as a reference energy budget. In a finite-width layer, the interface torque and energy advected or conducted through its boundaries must be accounted for. For example, the energy emitted from the layer in Killing units is $\int_R^{r_m}4\pi rFE\dd r=\E(R)-\E(r_m)$, where $r_m$ is the interface chosen to separate the layer from the disk. The observed luminosity additionally requires a radiation escape calculation. Consequently, the cold-orbit value should only be recovered when the corresponding endpoint and transport assumptions hold.

\section{Numerical method and reduced results}
\subsection{Flat-space verification}
The first numerical check uses the cylindrical rather than the spherical area factor: set $M=u=\C=0$, $A=r$ per unit normalized height, $\eta=\kappa=1$, $r\in[1,2]$, $\Omega(1)=0$, $\Omega(2)=0.2$, and $T(1)=T(2)=1$. Equations~\eqref{ode_o} and \eqref{ode_q} then reduce to the two-equation heat-conducting problem of Ref.~\cite{Paper1}, with $\J=K_L$ and $\E=K_E$ constant. An independent SciPy collocation calculation \cite{KierzenkaShampine2001,Virtanen2020}, with tolerance $10^{-11}$, reproduces both published fluxes to their displayed precision (Table~\ref{tab:flat}). This check concerns only the cylindrical reduction. The $M\to0$, $\md\to0$ limit of an astrophysical disk alone does not produce the original Couette boundary conditions: the area factor, surface cooling and wall rotation must also be changed explicitly.
\begin{table}[b]
\caption{Independent reproduction of Ref.~\cite{Paper1}, Table IV: $(\Omega_1,\Omega_2)=(0,0.2)$, equal wall temperatures, conduction parameter $\lambda=\kappa T_w/(\eta c^2)=1$.}
\label{tab:flat}
\begin{ruledtabular}\begin{tabular}{lcc}
&Published&Absolute error\\\hline
$K_L$&$-0.5459249467$&$3.6\times10^{-11}$\\
$K_E$&$-0.0137027569$&$8.8\times10^{-12}$\\
\end{tabular}\end{ruledtabular}
\end{table}

\subsection{A circular annulus with distributed cooling}
\label{sec:annulus}
To test the nonconstant Killing fluxes before solving the finite-inflow problem, a prescribed circular annulus is considered. It is externally supported, has no mass inflow and is mechanically driven at the outer boundary. Lengths are normalized by $R$, angular velocities by $1/R$, and the transport and temperature variables are scaled consistently so that the dimensionless parameters are $\eta=1$, $\kappa=0.2$, $\C=400(T-0.05)$. The area factor is proportional to $r^2$ (constant small opening angle), with the overall constant removed from all fluxes. The interval is $1\leq r\leq1.1$, $\Omega(1)=0$, $\Omega(1.1)=\sqrt{C/1.1^3}$, and $C=0.1476625$. The thermal conditions for the heat-conducting runs are $q^r(1)=0$ and $T(1.1)=0.05$.

Four runs are compared: Newtonian (N), flat relativistic (SR), Schwarzschild (GR), and Schwarzschild without radial conduction (GR0).\footnote{The SR run sets $f=1$ but keeps the outer angular velocity $\sqrt{C/1.1^3}$ of the gravitating star. It is therefore a flat-space Couette flow driven at a gravitationally motivated speed, which isolates the kinematic Lorentz factors at fixed driving. Because it does not describe the same accreting flow without gravity, the SR--GR differences do not define an invariant split between special- and general-relativistic effects.} In the Newtonian model the angular momentum carried by escaping radiation and heat is neglected, $\J'=0$, $\J=-A\eta r^2\Omega'$, $\E=\Omega\J+Aq^r$, and $\E'=-A\C$, with $q^r=-\kappa T'$. In the relativistic models Eqs.~\eqref{killing}, \eqref{ode_o} and \eqref{ode_q} apply, with $f=1$ or Schwarzschild $f$. In GR0 the temperature follows algebraically from $\C=\Phi$; no independent thermal boundary condition can be imposed. Therefore GR--GR0 also changes the thermal boundary-value structure, as is unavoidable in this singular conduction-free reduction. Since the width and the endpoint angular velocity are prescribed, none of these runs is a matched accretion solution, and the SR--N and GR--SR differences are specific to this annulus.

The systems are solved by collocation with 100 initial nodes and residual tolerance $10^{-8}$, repeated at $10^{-10}$ with 200 initial nodes. For each case the local energy identity is checked by independent quadrature,
\begin{equation}
\int A\Phi\dd r=\int A\C\dd r+[Aq^r]+\int A q^r a_r\dd r.
\label{localcheck}
\end{equation}
This is a balance of rest-frame heating and does not give the luminosity at infinity. The last term is signed and can therefore be negative. Each contribution is normalized by $\int A\Phi\dd r$.
\begin{figure}[t]
\includegraphics[width=\columnwidth]{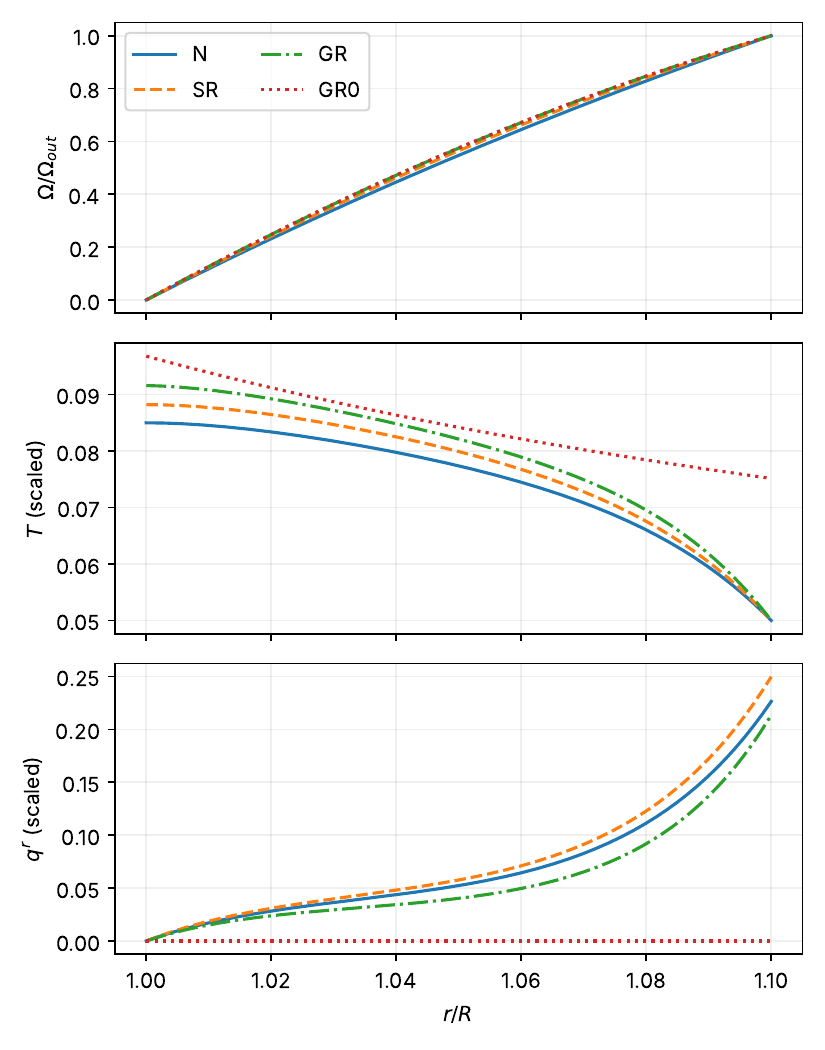}
\caption{Computed circular-annulus profiles, with temperature and heat flux in the dimensionless units of Sec.~\ref{sec:annulus}. The GR0 curve has no imposed outer thermal condition.}
\label{fig:annulus}
\end{figure}
\begin{table*}[t]
\caption{Numerical circular-annulus results. All temperatures and fluxes are scaled. Fractions are defined by Eq.~\eqref{localcheck}; the radial fraction is a net boundary transport term.}
\label{tab:runs}
\begin{ruledtabular}\begin{tabular}{lccccc}
Run&$T_{\max}$&$q^r(1.1)$&Vertical fraction&Radial fraction&Acceleration fraction\\\hline
N&0.085013&0.226395&0.795314&0.204686&0\\
SR&0.088232&0.249764&0.794157&0.206341&$-0.000498$\\
GR&0.091617&0.213563&0.829680&0.169975&0.000345\\
GR0&0.096814&0&1&0&0\\
\end{tabular}\end{ruledtabular}
\end{table*}

The computed profiles are shown in Fig.~\ref{fig:annulus} and the heat budgets in Table~\ref{tab:runs}. For the chosen coefficients the maximum temperature in SR exceeds its Newtonian value by $3.79\%$; because the N model sets $\J'=0$, this difference includes, besides the relativistic kinematics, the effect of the angular momentum removed by radiation, and the Schwarzschild value exceeds the SR value by $3.84\%$. The GR0 maximum is $5.67\%$ higher than that of the conducting GR annulus. The contribution of radial conduction to the integrated heating budget is approximately $20.5\%$ in N and $17.0\%$ in GR. These percentages depend on the imposed cooling and conductivity.

To find which of these results depend on the chosen coefficients, the N, SR and GR runs were repeated for $\kappa\in\{0.05,0.1,0.2,0.4,0.8\}$ and cooling coefficients $\{100,200,400,800\}$, with the other choices unchanged. In all 20 combinations the ordering $T_{\max}^{\rm N}<T_{\max}^{\rm SR}<T_{\max}^{\rm GR}$ persists. The SR--N increase ranges from $2.1\%$ to $6.8\%$ and the GR--SR increase from $2.0\%$ to $16.0\%$; the latter grows with $\kappa$ and with weaker cooling, whereas the former decreases with $\kappa$. The radial conduction fraction ranges from $6.8\%$ to $72\%$ in N and from $5.6\%$ to $66\%$ in GR. Within the scanned range, the ordering is therefore independent of the coefficients, whereas the size of either increase depends on them.

Because the GR0 run changes the thermal boundary-value structure, the conducting GR solution was also followed toward $\kappa\to0$ (Table~\ref{tab:kappa}). Its maximum temperature approaches the GR0 value from below, with a deficit that decreases approximately as $\kappa^{1/2}$, as expected for a conduction boundary layer at the outer wall whose width scales as $\kappa^{1/2}$. The conduction-free run is therefore the regular limit of the conducting solutions for the maximum temperature, and the $5.67\%$ difference quoted above is the finite-$\kappa$ effect at $\kappa=0.2$.
\begin{table}[b]
\caption{Approach of the conducting GR annulus to the conduction-free GR0 solution (cooling coefficient 400).}
\label{tab:kappa}
\begin{ruledtabular}\begin{tabular}{lccc}
$\kappa$&$T_{\max}$&$T_{\max}/T_{\max}^{\rm GR0}-1$&Radial fraction\\\hline
0.2&0.091617&$-0.0537$&0.170\\
0.05&0.094275&$-0.0262$&0.081\\
0.02&0.095189&$-0.0168$&0.050\\
0.005&0.095992&$-0.0085$&0.025\\
0.002&0.096292&$-0.0054$&0.015\\
0.0005&0.096552&$-0.0027$&0.008\\
GR0&0.096814&0&0\\
\end{tabular}\end{ruledtabular}
\end{table}

The numerical deviations of the energy and angular-momentum balances are small for these solutions (Appendix~\ref{app:verify}).

\section{A reduced finite-inflow solution}
\label{sec:inflow}
\subsection{Model}
The circular reductions above prescribe the width of the sheared region. To obtain a width as an output, a reduced accreting problem is solved with finite inflow and radial pressure support. The flow is equatorial and one-zone, with constant opening angle, so that $A\propto r^2$; the constant is removed from all fluxes. The mass flux $\md$ is constant and $u=-\md/(A\rho)$. The gas is ideal and monatomic, $P=\rho T$ and $e=\rho+\tfrac32P$, where $T$ denotes $k_BT/(\mu m_pc^2)$. The Killing balances~\eqref{killing} are retained with the complete inflow fluxes~\eqref{fluxes}, including Eqs.~\eqref{acc}, \eqref{shear_general} and the full heat vector of Eq.~\eqref{heat}. The radial balance is the $r$ component of Eq.~\eqref{cons} in mixed form,
\begin{equation}
\Pi\equiv A T^r{}_r,\qquad \Pi'=A\left(\Gamma^\lambda_{\mu r}T^\mu{}_\lambda-\C U_r\right),
\label{radflux}
\end{equation}
with the complete stress tensor, so that the radial viscous stress, the heat--momentum terms and the radiative recoil are all retained. Because $\sigma^{rr}$ contains $u'$, this balance is of second order in $\rho$; the radial momentum flux $\Pi$ is therefore introduced as an additional unknown, as anticipated in Sec.~\ref{sec:remaining}. The unknowns are $(\Omega,T,\ln\rho,\J,\E+\md,\Pi)$; the rest-mass flux is removed from $\E$ for numerical conditioning. The three fluxes are affine in $(\Omega',T',(\ln\rho)')$, which are obtained at each radius by solving a $3\times3$ linear system. Its determinant is obtained in closed form in Proposition~\ref{prop:solv}; it vanishes only for $u=0$, both in Schwarzschild spacetime and in the Newtonian model, so that no sonic condition arises. The equatorial ansatz omits the angular derivative of $\sqrt{-g}\,T^\vartheta{}_r$, which in a height-integrated model is a stress flux through the disk faces, consistently with the treatment of $\J$ and $\E$. Evaluated on the computed GR solution, it does not exceed $9\times10^{-4}$ of the gravitational term $wff'b^2/2$. The projection of Eq.~\eqref{radflux} orthogonal to $U^\mu$ is Eq.~\eqref{mom}. Its truncation to the pressure gradient, $wa^r+(f+u^2)P'=0$, is used below as a comparison case.

The viscous stress $\pi^{\mu\nu}=-2\eta\sigma^{\mu\nu}$ is isotropic: the same $\alpha$-viscosity acts on the rotational shear and on the radial compression of the settling gas. Turbulent stresses generated by the magnetorotational instability are anisotropic, and thin-disk models usually retain only the $r\phi$ component. For comparison, a variant (R$\phi$) is therefore also solved in which the viscous stress is restricted to the comoving $r\phi$ shear, $\pi^{\mu\nu}=-2\eta\sigma_{\hat r\hat\phi}(e_{\hat r}^\mu e_{\hat\phi}^\nu+e_{\hat\phi}^\mu e_{\hat r}^\nu)$, where $e_{\hat r}$ and $e_{\hat\phi}$ are the unit vectors obtained by projecting and orthonormalizing $\partial_r$ and $\partial_\phi$ orthogonally to $U^\mu$. This stress is symmetric, trace-free and orthogonal to $U^\mu$, and contains no normal components in the comoving frame. Without normal viscous stresses the radial balance no longer determines $(\ln\rho)'$ through $\Pi$, and in this variant it is used in the form $wa^r+(f+u^2)P'=0$. The variant therefore also omits the radial heat--momentum terms. On the isotropic GR solution these reach about $8\%$ of the gravitational term $wff'b^2/2$ near the surface, compared with about $36\%$ for the radial viscous terms, so that the comparison mainly tests the effect of the normal viscous stresses.

The transport and cooling closures are
\begin{equation}
\eta=\frac{\alpha P}{\Omega_K},\quad \kappa=k_c\,C^{1/2}\frac{(T/C)^3}{\rho},\quad \C=k_r\,C^{3/2}\frac{(T/C)^4}{\rho r^2},
\label{inflowclosure}
\end{equation}
with $k_r=k_c/(4h^2)$. The viscosity is the closure of Eq.~\eqref{closure} with $c_s^2=P/w$ and $\ell=c_s/\Omega_K$, for which $\alpha wc_s\ell=\alpha P/\Omega_K$ exactly. The other two closures mimic radiative conduction, $\kappa\propto T^3/\rho$, and the one-zone gray cooling of Sec.~\ref{sec:model}, $F\propto T^4/\Sigma$ with $H=hr$, using one opacity for both, and they make the Newtonian problem invariant under a change of $C$ at fixed $T/C$, $\Omega/\sqrt C$, $u/\sqrt C$ and $\md/\sqrt C$. The parameters are $\alpha=0.1$, $h=0.3$ and an outer radius $r_{\rm out}=1.5R$. At $r_{\rm out}$ the boundary conditions are $\Omega=\Omega_K$, $T=h^2C/r_{\rm out}$, so that the isothermal sound speed $c_s=\sqrt{T}$ is $h$ times the Keplerian speed, and a fixed density $\rho_{\rm out}=1$. Because $\md\propto\rho_{\rm out}$ and $\eta\propto\rho$, whereas $\kappa\propto1/\rho$ and $\C\propto1/\rho$, the outer density is not a pure scale: together with $k_r$ it fixes the effective optical depth and hence the ratio of conduction and cooling to viscous heating. The additional condition required by the second-order radial balance is imposed at $r_{\rm out}$: $(\ln\rho)'$ equals the value given at the same state by the truncated balance $wa^r+(f+u^2)P'=0$, so that the outer flow joins a pressure-supported disk without a viscous boundary layer. At the surface $\Omega(R)=0$ and $q^r(R)=0$; the surface density is an output. The insulating condition is a test choice; stellar thermal conditions are discussed in Sec.~\ref{sec:remaining}. The coefficient $k_r$ is chosen so that heating and cooling balance locally in a Keplerian disk at $r_{\rm out}$, and $\md$ follows from the thin-disk torque relation with a surface specific angular momentum $\sqrt{GMR}$; neither is subsequently adjusted. The angular-momentum eigenvalue $j=-\J(R)/\md$ and the width are outputs.

The Newtonian model (N) uses the same closures and boundary conditions, with $\J=-\md r^2\Omega-A\eta r^2\Omega'$, $\J'=0$, $\E=-\md(u^2/2+r^2\Omega^2/2+5T/2-M/r)-A\eta r^2\Omega\Omega'-As_{rr}u+Aq^r$, $\E'=-A\C$, $q^r=-\kappa T'$, and the Navier--Stokes radial balance $\Pi=A(\rho u^2+P-s_{rr})$, $\Pi'=A[(2P-2s_{\vartheta\vartheta}+\rho r^2\Omega^2)/r-\rho M/r^2]$, where $s_{rr}=\tfrac43\eta(u'-u/r)$ and $s_{\vartheta\vartheta}=s_{\phi\phi}=-\tfrac23\eta(u'-u/r)$ are the radial and tangential normal viscous stresses. The radial viscous work term $-As_{rr}u$ is the Newtonian limit of the corresponding term contained in $\sigma^r{}_t$; without it the two models differ at order $C^0$. The system is solved by collocation \cite{KierzenkaShampine2001,Virtanen2020} with residual tolerance $10^{-10}$, starting from the solution of the truncated model.

\subsection{Results}
\begin{figure}[t]
\includegraphics[width=\columnwidth]{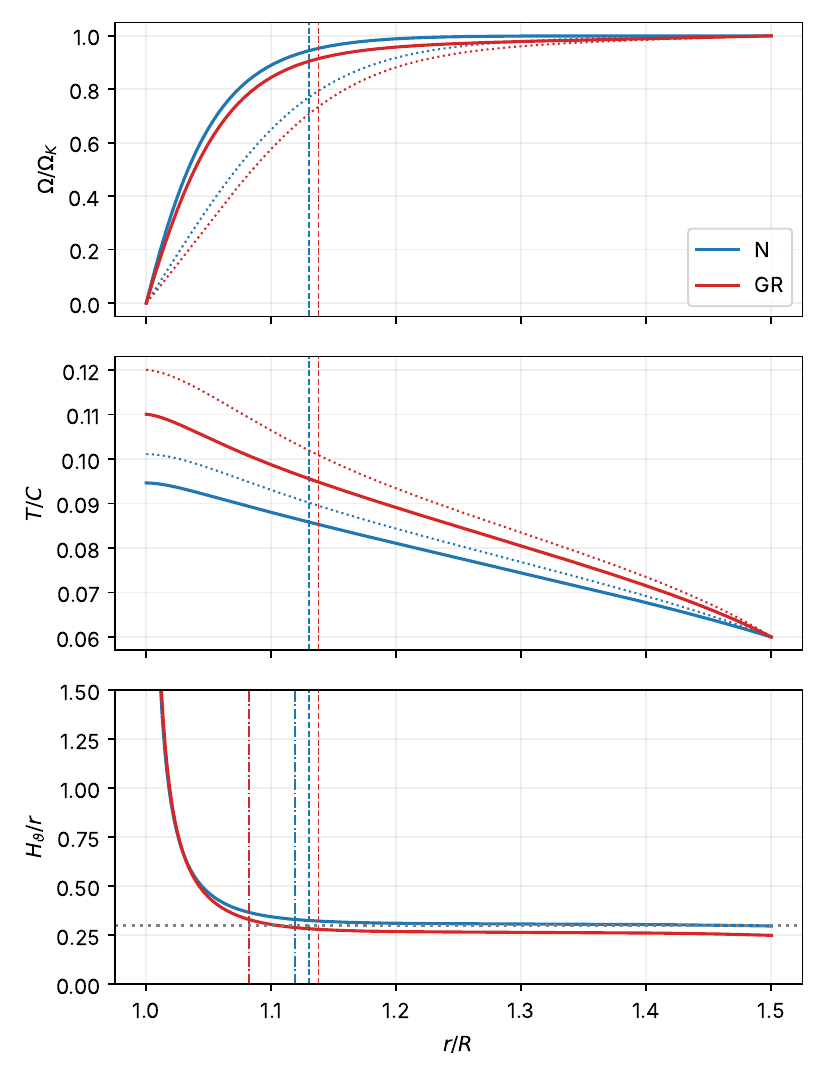}
\caption{Reduced finite-inflow solutions with the complete radial balance (solid; N blue, GR red): angular velocity relative to the local Keplerian value, temperature, and the a posteriori scale height of Eq.~\eqref{height}. Dotted curves in the upper two panels are the solutions of the truncated balance. Dashed vertical lines mark $r_m$; dash-dotted lines in the lower panel mark the radius inside which $H_\vartheta>1.1\,hr$. The horizontal dotted line marks the prescribed opening angle $h=0.3$.}
\label{fig:inflow}
\end{figure}

Table~\ref{tab:inflow} and Fig.~\ref{fig:inflow} compare the N and GR solutions for the reference compactness. In both, $\Omega$ increases from zero to a maximum at $r_m$ and approaches the Keplerian profile outside it. The flow is subsonic throughout. The Mach number is evaluated with the radial velocity measured by a static observer, $u/(fb)$, and the isothermal sound speed $c_s=\sqrt{P/w}$ (in N, $u$ and $\sqrt T$). Its largest values, $0.70$ (N) and $0.65$ (GR), occur at $r\approx1.05R$ and $1.08R$, inside a shallow minimum of the density at $1.08R$ and $1.13R$. Closer to the star the density rises again, by less than in the truncated model. With insulated walls the maximum temperature is attained at the surface. Relative to N, the Schwarzschild solution has a $6\%$ larger dynamical width $r_m-R$, a $16\%$ higher maximum temperature, a larger radiated Killing energy, and an angular-momentum eigenvalue that is larger in units of $\md\sqrt{GMR}$. That eigenvalue, however, lies below the Keplerian angular momentum at the surface, $L_K(R)=\sqrt{GMR}/\sqrt{1-3C}=1.340\sqrt{GMR}$. About $48\%$ of the radiated energy in the domain is emitted inside $r_m$ in both models. The stability indicators of Sec.~\ref{sec:discussion} are $\max\sqrt{q_\mu q^\mu}/w=6.3\times10^{-3}$ and $\max\sqrt{\pi_{\mu\nu}\pi^{\mu\nu}}/w=3.5\times10^{-2}$ in the GR solution. These values are small enough for a near-equilibrium interpretation in this reduced model.

With $T=k_BT/(\mu m_pc^2)$ and $\mu=0.6$, the maximum temperatures correspond to $k_BT\approx7.9$ MeV (N) and $9.1$ MeV (GR). At such temperatures radiation pressure and pair production, which are omitted here, would dominate, and an ideal, gas-pressure-dominated plasma is not an adequate description. The prescribed opening angle $h=0.3$ also describes a geometrically thick flow, outside the formal range of the one-zone thin-layer balances. Because the outer density is not related to a physical opacity, the model does not fix a dimensional accretion rate either. For comparison, the Newtonian neutron-star boundary-layer solutions of Ref.~\cite{PophamSunyaev2001}, which include radiation pressure, advection and radiative transport with their own vertical and radiative closures, describe gas hotter than about $10^8$ K, three orders of magnitude below the present temperatures, and a layer that expands radially to more than a stellar radius near the Eddington luminosity. No quantitative comparison with those solutions is attempted here.

The terms omitted by the truncated balance $wa^r+(f+u^2)P'=0$ are not small in this problem. Evaluated on the solutions of the truncated model, they reach $14\%$ (N) and $15\%$ (GR) of the gravitational term $w f f'b^2/2$. On the full solutions, where they partly replace the pressure gradient in supporting the slowly rotating gas, they reach $35\%$ (N) and $24\%$ (GR) of the gravitational term at the surface, and $3$--$4\%$ at $r_m$. Their inclusion reduces $r_m-R$ from $0.203R$ to $0.130R$ (N) and from $0.219R$ to $0.138R$ (GR), lowers the maximum temperature by $6\%$ (N) and $8\%$ (GR), and reduces the GR--N differences in width and maximum temperature from $8\%$ and $18.8\%$ to $6\%$ and $16\%$ (dotted curves in Fig.~\ref{fig:inflow}). A change of the outer derivative condition by $\pm0.3$ in $(\ln\rho)'$, compared with $(\ln\rho)'(r_{\rm out})\approx1.6$ (N) and $2.7$ (GR), changes $r_m$ by at most $0.004R$, $T_{\max}$ by $0.4\%$ and $j$ by $0.05\%$. A condition of vanishing radial viscous stress at $r_{\rm out}$ instead produces a viscous boundary layer there and increases $r_m-R$ by about one third; the outer mechanical condition is therefore part of the model specification.

Because the maximum temperature of the insulated solutions lies at the surface, where $q^r(R)=0$ is imposed, the runs were repeated with a prescribed surface temperature $T(R)=\tau_sC$, all other choices unchanged (Table~\ref{tab:fixedT}). Heat is then conducted into the star, at rates between $0.27$ and $0.54\,\md C$, and the maximum temperature moves away from the surface. For $\tau_s=0.06$, the outer-boundary value, the GR maximum temperature exceeds the N value by $15\%$, but the GR width is $7\%$ smaller than the N width; for $\tau_s=0.08$ the two values are $11\%$ and $+2\%$.

The R$\phi$ variant defined in Sec.~\ref{sec:inflow} shows that the reduction of the width relative to the truncated model is caused by the normal viscous stresses of the isotropic closure. With the viscous stress restricted to the $r\phi$ shear, $r_m=1.201R$ (N) and $1.218R$ (GR) for the insulated surface, close to the truncated values $1.203R$ and $1.219R$ (Table~\ref{tab:fixedT}). In this variant the GR maximum temperature exceeds the N value by $19\%$ for both surface conditions, and the GR width is $8\%$ larger for the insulated surface and equal to within $0.3\%$ for $\tau_s=0.06$. The largest local Mach number is $0.48$ in both models.

Of the GR--N differences, only the higher maximum temperature of the GR solution, by $11$--$19\%$, persists for both viscosity closures and all three surface conditions tested. The sign of the width difference changes with the surface thermal condition. Its magnitude, between $-7\%$ and $+8\%$, is smaller than the change produced by the viscosity closure (about $35\%$) or by the outer mechanical condition (about one third). At the present level of modelling, the computed width is therefore controlled mainly by the closures and boundary conditions.

The Newtonian limit was tested by solving the GR problem for $C=10^{-4}$ to $0.148$ with all scaled parameters fixed. The differences $(j_{\rm GR}-j_{\rm N})/C$ and $(T_{\max,{\rm GR}}-T_{\max,{\rm N}})/C^2$ tend to the finite limits $0.982$ and $0.0466$ as $C\to0$ (Table~\ref{tab:nlimit}). The relativistic solution therefore reduces to the Newtonian one with corrections linear in the compactness, and the remaining differences are not numerical. Proposition~\ref{prop:nlimit} establishes this formally: the scaled GR equations, including the radial momentum flux and its source, are an $O(C)$ perturbation of the Newtonian ones.

The scale height of Eq.~\eqref{height}, evaluated a posteriori, is close to the prescribed $hr$ in the outer part of the domain, but exceeds it by more than $10\%$ inside $r=1.119R$ (N) and $1.082R$ (GR). It reaches $H_\vartheta\approx0.5r$ at $r\approx1.04R$ and $H_\vartheta\approx r$ at $r\approx1.02R$, and it diverges at the surface (Fig.~\ref{fig:inflow}). The radius $r_m$ lies just outside this region, at $1.130R$ (N) and $1.138R$ (GR), so that the width is determined close to the place where the constant-opening-angle model ceases to be self-consistent; in N the margin is only $0.01R$. The width difference between the two models should be read with this qualification, and inside this radius the vertical extent and the spreading of matter over the surface must be calculated.
\begin{table}[b]
\caption{Reduced finite-inflow solutions for $C=0.1476625$, $\alpha=0.1$, $h=0.3$ and $r_{\rm out}=1.5R$, with the complete radial momentum balance and, for comparison, with the truncated balance $wa^r+(f+u^2)P'=0$. Here $j$ is in units of $\md\sqrt{GMR}$, $\mathcal M=|u|/(fbc_s)$ with $c_s^2=P/w$ is the locally measured Mach number, $L_{\rm dom}=\E(R)-\E(r_{\rm out})$ is the Killing energy radiated in the domain, and $f_m$ is its fraction emitted inside $r_m$.}
\label{tab:inflow}
\begin{ruledtabular}\begin{tabular}{lcccc}
&\multicolumn{2}{c}{Full radial balance}&\multicolumn{2}{c}{Truncated}\\
&N&GR&N&GR\\\hline
$j$&1.0041&1.1681&1.0110&1.1758\\
$T_{\max}/C$&0.09461&0.11005&0.10108&0.12005\\
$r_m/R$&1.130&1.138&1.203&1.219\\
$L_{\rm dom}/(\md C)$&0.285&0.379&0.257&0.332\\
$f_m$&0.482&0.485&0.589&0.613\\
$\mathcal{M}$ at $R$&0.580&0.461&0.231&0.169\\
$\ln[\rho(R)/\rho(r_{\rm out})]$&$-0.278$&0.069&0.608&1.034\\
$\max\mathcal{M}$&0.695&0.651&0.469&0.475\\
\end{tabular}\end{ruledtabular}
\end{table}
\begin{table}[b]
\caption{Dependence of the finite-inflow solutions on the viscosity closure (isotropic, or restricted to the comoving $r\phi$ shear) and on the surface thermal condition (insulated, or $T(R)=\tau_sC$), at $C=0.1476625$.}
\label{tab:fixedT}
\begin{ruledtabular}\begin{tabular}{llcccc}
&&\multicolumn{2}{c}{$T_{\max}/C$}&\multicolumn{2}{c}{$r_m/R$}\\
Closure&Surface&N&GR&N&GR\\\hline
isotropic&insulated&0.09461&0.11005&1.130&1.138\\
isotropic&$\tau_s=0.06$&0.07902&0.09112&1.211&1.195\\
isotropic&$\tau_s=0.08$&0.08358&0.09315&1.182&1.185\\
R$\phi$&insulated&0.10125&0.12005&1.201&1.218\\
R$\phi$&$\tau_s=0.06$&0.08617&0.10270&1.268&1.269\\
\end{tabular}\end{ruledtabular}
\end{table}
\begin{table}[b]
\caption{Newtonian limit of the GR finite-inflow solution with the complete radial balance; N values are $j=1.004069$ and $T_{\max}/C=0.094610$, independent of $C$.}
\label{tab:nlimit}
\begin{ruledtabular}\begin{tabular}{lccc}
$C$&$j_{\rm GR}$&$(j_{\rm GR}-j_{\rm N})/C$&$(T_{\max,{\rm GR}}-T_{\max,{\rm N}})/C^2$\\\hline
$10^{-4}$&1.004167&0.9821&0.0466\\
$10^{-3}$&1.005052&0.9830&0.0467\\
$10^{-2}$&1.013987&0.9917&0.0486\\
0.03&1.034389&1.0107&0.0533\\
0.1&1.111166&1.0710&0.0787\\
0.1477&1.168058&1.1106&0.1046\\
\end{tabular}\end{ruledtabular}
\end{table}

\section{Remaining conditions for the full problem}
\label{sec:remaining}
For the intended accreting boundary layer the angular velocity must satisfy $\Omega(R)=0$ and approach $\Omega_K$ outside the shear maximum. One may define the dynamical width by $\Delta r=r_m-R$, where $r_m$ is the first maximum of $\Omega(r)$ joining the outward-decreasing disk profile; alternative threshold definitions must be reported separately. This radius is an output, unlike the prescribed gap of Sec.~\ref{sec:annulus}, as in the reduced solution of Sec.~\ref{sec:inflow}. The energy and angular-momentum fluxes at a finite matching radius must be consistent with the exterior disk solution including its interface torque. The Novikov--Thorne zero-torque flux \cite{NovikovThorne1973,PageThorne1974} at the stellar surface must not be imposed independently of this matching. In the asymptotic region the finite-torque correction becomes subleading relative to the Newtonian thin-disk flux, provided the disk remains thin and radiatively efficient.

A possible stellar thermal condition is a specified local surface temperature, or a radiative/thermal impedance relating the inward conducted flux to the temperature difference between the gas and the stellar envelope. A condition of zero radial heat flux corresponds to an insulating surface, which is a special case. Likewise, a finite mass flux with $u(R)=0$ would require a singular surface density unless the one-zone model terminates above the surface. An absorbing boundary can instead specify an appropriate pressure or nonzero inflow matched to the stellar atmosphere. A sonic regularity condition is necessary only if the particular solution passes through a critical point; it cannot be imposed in advance on a wholly subsonic solution.

In a one-zone approximation the continuity equation eliminates $\rho$ in favor of $u$ and $H$. Beyond the reduced model of Sec.~\ref{sec:inflow}, one must select a consistent vertical closure based on Eq.~\eqref{height} or its extension, a transport prescription for $\eta$, opacity including absorption, and enough independent boundary conditions to determine the integration constants of Eqs.~\eqref{killing} and \eqref{mom}. The radial momentum flux used in Sec.~\ref{sec:inflow} carries over to a variable-height model, where the radial flux balance must in addition include the tilted-face stress flux. Because the complete radial balance is of second order in the density, such a model requires one mechanical boundary condition beyond those of a pressure-gradient-only model; Sec.~\ref{sec:inflow} shows that the solution depends on this choice. The entropy projection then provides an independent consistency check. A solution of this variable-height problem, and a quantitative comparison with the Newtonian models of Refs.~\cite{PophamNarayan1995,PophamSunyaev2001}, which use different radiative and vertical closures, have not been obtained in the present work.

\section{Discussion and conclusions}
\label{sec:discussion}
The circular-flow reduction establishes an exact coupling between heat and angular momentum in Schwarzschild spacetime. Elimination of the radial heat flux changes the coefficient of the angular-velocity gradient from the cubic Lorentz factor in the viscous stress to a linear factor in the reduced equation, while the energy flux enters the angular balance explicitly. The acceleration in the heat law includes the gravitational and rotational terms and vanishes for circular geodesic motion. These results extend the corresponding identities of the flat-space formulation and provide a test for a finite-inflow code. The vertical balance at fixed radius gives a scale height inversely proportional to $U^t\Omega$, which identifies the slowly rotating region next to the star as the place where a thin one-zone description fails.

The cold-orbit calculation gives a boundary-layer fraction of $65.23\%$ of the available accretion energy for the reference star, compared with $50\%$ in the Newtonian limit, and $68.6\%$ for a $12.5$ km star. These results follow from endpoint energies under restrictive assumptions; they cannot determine the partition of dissipated heat between radiation, conduction and advection. The annulus calculations show that a cooled conducting flow satisfies the nonconstant Killing balances; over the parameter scan, only the ordering of the N, SR and GR temperatures is independent of the coefficients. The reduced finite-inflow solution shows that the formulation, with the complete radial momentum balance, produces regular accreting solutions with a computed width and the correct Newtonian limit. The derivative system of this model is nonsingular for any nonzero inflow, with a closed-form determinant in Schwarzschild spacetime. With an isotropic viscosity the normal viscous stresses are not negligible next to the star and reduce the computed width by about one third; with the viscous stress restricted to the $r\phi$ shear the pressure-gradient-only results are recovered. The relativistic layer is hotter for both closures and all surface thermal conditions tested, whereas the sign of the width difference depends on the surface condition, and its magnitude is smaller than the effect of the closures.

A local $\alpha$-viscosity is a phenomenological assumption in the boundary layer, where the conventional magnetorotational mechanism is ineffective in regions of outward-increasing angular velocity and nonlocal acoustic transport may be important \cite{BelyaevRafikovStone2013a,BelyaevRafikovStone2013b,PhilippovRafikovStone2016}. Moreover, the first-order Eckart theory is not generally causal or dynamically stable \cite{HiscockLindblom1985}. Causal alternatives include second-order transient theories \cite{IsraelStewart1979} and first-order theories in general hydrodynamic frames \cite{Bemfica2022}; the stationary circular reduction should be rederived in such a framework before the heat--momentum coupling is interpreted dynamically. Small values of $\sqrt{q_\mu q^\mu}/w$ and $\sqrt{\pi_{\mu\nu}\pi^{\mu\nu}}/w$ are necessary checks for a near-equilibrium interpretation, but do not cure the instability. In the reduced finite-inflow solution they do not exceed $6.3\times10^{-3}$ and $3.5\times10^{-2}$; for the annulus runs they cannot be evaluated, because those runs do not specify $w$. In a causal first-order or second-order theory the constitutive relations acquire additional terms proportional to the time derivatives of the dissipative fluxes or to the gradients of the energy density. In a stationary circular flow, the comoving derivatives of $\pi^{\mu\nu}$ and $q^\mu$ vanish only to the extent that the flow is strictly circular. The circular reduction is therefore expected to persist at leading order, but this has not been demonstrated here.

The reduced finite-inflow solutions lie at temperatures of several MeV, where radiation pressure and pair production would dominate, and their geometry, transport and surface thermal condition are prescribed. They test the formulation, but they do not show how relativity changes the width or luminosity of an actual boundary layer, and, being stationary, they say nothing about its stability. Quantitative conclusions for neutron stars would require a causal transport model, a self-consistent vertical structure and a variable-height solution matched to a stellar atmosphere.

A further extension of the flat-space problem of Ref.~\cite{Paper1} is the subject of a companion paper in preparation \cite{GelekvaHelical2026}. It adds an axial velocity component, so that the flow between the cylinders becomes helical and a third conserved flux appears, and it includes viscous and Ohmic dissipation, heat conduction and magnetic induction, as an idealized model of the shear layer of a relativistic jet. The Killing-flux balances used here for the neutron-star layer and the helical-flow balances of that work are two applications of the same heat--momentum coupling.

\begin{acknowledgments}
The author thanks Prof.~Andria Rogava for guidance and consultation during the development of this work, and Ilia State University, where this research was conducted during the author's employment as a research assistant.
\end{acknowledgments}

\section*{Data availability}
The data that support the findings of this article, including the scripts that produce all figures and tables, the computed profiles and the numerical checks cited in the appendices, are available from the author upon reasonable request.

\appendix
\section{Verification of the numerical solutions}
\label{app:verify}
A direct tensor-projection check at 100 randomly selected timelike equatorial states with finite inflow verifies the two explicit shear components and the four-acceleration, as well as the trace and orthogonality of shear and orthogonality of heat, to absolute errors below $10^{-12}$ in the chosen units. This test concerns the local kinematics only. For the four annulus runs the residuals of the integrated Killing balances and the local thermal identity were evaluated on a uniform grid of 10001 points. The normalized residuals are reported in Table~\ref{tab:accuracy}. For fluxes whose values vanish, normalization uses a nonzero flux scale; the energy residual uses the change in energy flux across the annulus, and the angular residual uses the inner angular-momentum flux. Refinement compares the profiles of $\Omega,T,\J,\E$ with each variable normalized by its maximum absolute value. The residuals do not test the radial or vertical momentum equations, which are not part of the prescribed circular-annulus model. For the finite-inflow runs, the radial momentum flux and its source, Eq.~\eqref{radflux}, were compared with an independent computer-algebra evaluation of $\nabla_\mu T^\mu{}_r+\C U_r$ for analytic test profiles, with relative agreement $10^{-12}$. The size of the omitted face flux and the split of the radial terms into viscous and heat--momentum parts, quoted in Sec.~\ref{sec:inflow}, were obtained by evaluating the corresponding tensor expressions on the computed GR solution. Because all components of Eq.~\eqref{cons} are imposed, the comoving thermal identity~\eqref{thermal} is satisfied by the exact solution; its residual, with the entropy and heat-flux divergence evaluated by finite differences on 20001 points, is an independent check of the flux expressions.
\begin{table}[h]
\caption{Maximum deviations over the four annulus runs and the two finite-inflow runs. For the finite-inflow runs the balances are evaluated by trapezoidal quadrature on 20001 points, and the thermal identity by finite differences, whose error dominates its residual.}
\label{tab:accuracy}
\begin{ruledtabular}\begin{tabular}{lc}
Check&Largest deviation\\\hline
Killing-energy balance&$5.3\times10^{-9}$\\
Killing-angular balance&$1.1\times10^{-9}$\\
Comoving thermal balance&$4.3\times10^{-9}$\\
Profile refinement&$4.8\times10^{-9}$\\
Collocation RMS residual&$1.0\times10^{-8}$\\
\multicolumn{2}{l}{\emph{Finite-inflow runs (N and GR)}}\\
Killing-energy balance&$1.9\times10^{-9}$\\
Killing-angular balance (GR)&$1.7\times10^{-10}$\\
Radial momentum-flux balance&$6.5\times10^{-10}$\\
Comoving thermal identity&$7.9\times10^{-8}$\\
Profile refinement&$6.7\times10^{-12}$\\
\end{tabular}\end{ruledtabular}
\end{table}
\section{Propositions and proofs}
\label{app:proofs}
This appendix states the analytical results of the main text as propositions and proves them. Each algebraic identity below was also checked with computer algebra. Two of them could not be reduced to zero symbolically because of square-root branches; at random physical states they hold to $10^{-14}$. Throughout, $f=1-2M/r$, primes denote $\dd/\dd r$, and the nonzero Christoffel symbols on the equator are
\begin{align*}
&\Gamma^t_{tr}=\tfrac{f'}{2f},\quad \Gamma^r_{tt}=\tfrac{ff'}{2},\quad \Gamma^r_{rr}=-\tfrac{f'}{2f},\quad \Gamma^r_{\phi\phi}=-rf,\\
&\Gamma^r_{\vartheta\vartheta}=-rf,\quad \Gamma^\vartheta_{r\vartheta}=\Gamma^\phi_{r\phi}=\tfrac1r,\quad \Gamma^\vartheta_{\phi\phi}=-\sin\vartheta\cos\vartheta,
\end{align*}
together with $\Gamma^\phi_{\vartheta\phi}=\cot\vartheta$, which vanishes on the equator.

\begin{proposition}[Kinematics]\label{prop:kin}
Let $U=(b,u,0,d)$ with $d=\Omega b$ and components depending on $r$ only. Then (i) $U_\mu U^\mu=-1$ if and only if $b$ is given by Eq.~\eqref{ut}; (ii) on the equator $\theta=u'+2u/r$ and $a^\mu$ is given by Eqs.~\eqref{acc}; (iii) $\sigma^{r\phi}$ and $\sigma^{rt}$ are given by Eqs.~\eqref{shear_general}; (iv) at any $\vartheta$, $a^\vartheta=-\sin\vartheta\cos\vartheta\,d^2$.
\end{proposition}
\begin{proof}
(i) $U_\mu U^\mu=-fb^2+u^2/f+r^2\Omega^2b^2$, which equals $-1$ exactly for the stated $b$. (ii) $\theta=(-g)^{-1/2}\partial_r[(-g)^{1/2}u]$ with $(-g)^{1/2}=r^2\sin\vartheta$. The acceleration $a^\mu=u\,\partial_rU^\mu+\Gamma^\mu_{\nu\lambda}U^\nu U^\lambda$ gives $a^t=ub'+2\Gamma^t_{tr}ub$, $a^r=uu'+\Gamma^r_{tt}b^2+\Gamma^r_{rr}u^2+\Gamma^r_{\phi\phi}d^2$ and $a^\phi=ud'+2\Gamma^\phi_{r\phi}ud$, which are Eqs.~\eqref{acc}. (iii) With $\nabla^{(\mu}U^{\nu)}=\tfrac12(g^{\mu\alpha}\nabla_\alpha U^\nu+g^{\nu\alpha}\nabla_\alpha U^\mu)$, one has $g^{rr}\nabla_rU^\phi=f(d'+d/r)$ and $g^{\phi\phi}\nabla_\phi U^r=r^{-2}\Gamma^r_{\phi\phi}d=-fd/r$, so $\nabla^{(r}U^{\phi)}=\tfrac12fd'$. Similarly, $g^{rr}\nabla_rU^t=f b'+\tfrac12f'b$ and $g^{tt}\nabla_tU^r=-\tfrac12f'b$, so $\nabla^{(r}U^{t)}=\tfrac12fb'$. Adding $U^{(\mu}a^{\nu)}$ and $-\tfrac13\theta h^{\mu\nu}$, with $h^{r\phi}=ud$ and $h^{rt}=ub$, gives Eqs.~\eqref{shear_general}. (iv) Since $U^\vartheta=0$ and no metric component other than $g_{\phi\phi}$ depends on $\vartheta$, $a^\vartheta=\Gamma^\vartheta_{\phi\phi}(U^\phi)^2$.
\end{proof}

\begin{proposition}[Circular reduction]\label{prop:circ}
For $u=0$, Eqs.~\eqref{circular} hold, $\Phi=2\eta\sigma_{\mu\nu}\sigma^{\mu\nu}=\eta r^2\gamma^4(\Omega')^2\geq0$, and the Killing fluxes satisfy Eqs.~\eqref{ode_o} and~\eqref{ode_q} identically. In addition, $E-\Omega L=1/b$.
\end{proposition}
\begin{proof}
With $u=0$, $b=(f-r^2\Omega^2)^{-1/2}$ and $b'=b^3(r\Omega^2-M/r^2+r^2\Omega\Omega')$. Only $a^r=fb^2(M/r^2-r\Omega^2)$ survives, which gives $a_r$. Then
$fd'+da^r=fb\Omega'+f\Omega b^3r^2\Omega\Omega'=fb\Omega'(1+r^2\Omega^2b^2)=f^2b^3\Omega'$,
because $1+r^2\Omega^2b^2=fb^2$. This gives $\sigma^{r\phi}$. The same substitution gives $fb'+ba^r=fb^3r^2\Omega\Omega'$, which is $\sigma^{rt}=(r^2\Omega/f)\sigma^{r\phi}$. Next,
$\sigma_{\mu\nu}\sigma^{\mu\nu}=2g_{rr}g_{\phi\phi}(\sigma^{r\phi})^2+2g_{rr}g_{tt}(\sigma^{rt})^2=2(\sigma^{r\phi})^2r^2(f-r^2\Omega^2)/f^2=2(\sigma^{r\phi})^2r^2/(f^2b^2)$,
so that $\Phi=\eta r^2f^2b^4(\Omega')^2=\eta r^2\gamma^4(\Omega')^2$, with $\gamma=\sqrt f\,b$. With $L=r^2\Omega b$, $E=fb$, $\sigma^r{}_\phi=r^2\sigma^{r\phi}$ and $\sigma^r{}_t=-f\sigma^{rt}$, the fluxes are those displayed before Eq.~\eqref{ode_o}. Forming $(r^2\Omega/f)\E-\J$ cancels the heat terms, and the viscous terms combine to $A\eta r^2fb^3\Omega'(f-r^2\Omega^2)=A\eta r^2fb\,\Omega'$, which is Eq.~\eqref{ode_o}. Forming $\E-\Omega\J$ cancels the viscous terms and leaves $Abq^r(f-r^2\Omega^2)=Aq^r/b$, which is Eq.~\eqref{ode_q}. Finally, $E-\Omega L=b(f-r^2\Omega^2)=1/b$.
\end{proof}

\begin{proposition}[Zero radial heat flux]\label{prop:zeroq}
Let $(\Omega,\J,\E)$ be a stationary circular solution of Eqs.~\eqref{killing} on an interval with $q^r\equiv0$. Then $\C=\Phi$ there. In particular, if $\C\equiv0$ then $\Omega'\equiv0$, so that a sheared stationary circular flow with zero radial heat flux requires a local cooling sink equal to the viscous heating.
\end{proposition}
\begin{proof}
By Eq.~\eqref{ode_q}, $q^r\equiv0$ is equivalent to $\E=\Omega\J$. Differentiating and using Eq.~\eqref{killing} with $4\pi rF=A\C$ gives $-A\C E=\Omega'\J-A\C\Omega L$, that is, $\Omega'\J=-A\C(E-\Omega L)=-A\C/b$ by Proposition~\ref{prop:circ}. With $q^r=0$, $\J=-A\eta r^2f^2b^3\Omega'$, and therefore $A\C/b=A\eta r^2f^2b^3(\Omega')^2$, which is $\C=\Phi$. If $\C\equiv0$, then $\Phi\equiv0$, and $\eta>0$ gives $\Omega'\equiv0$.
\end{proof}

\begin{proposition}[Zero-flux temperature]\label{prop:tolman}
For $u=0$ and $\kappa>0$, $q^r\equiv0$ on an interval if and only if $T\exp(\int a_r\,\dd r)$ is constant there. For $\Omega\equiv0$ this is the Tolman--Ehrenfest relation $T\sqrt f=\mathrm{const}$.
\end{proposition}
\begin{proof}
$q^r=-\kappa f(T'+Ta_r)$ with $f>0$ vanishes if and only if $(\ln T)'=-a_r$. For $\Omega=0$, $a_r=b^2M/r^2=f'/(2f)$, so $\exp(\int a_r\dd r)=\sqrt f$.
\end{proof}

\begin{proposition}[Vertical scale height]\label{prop:height}
For $U^\vartheta=0$, $\partial_\vartheta\Omega=0$ at the equator and negligible vertical viscous and heat-flux terms, the pressure satisfies $\partial_zP=-wb^2\Omega^2z+O(z^2)$ at fixed $r$, with $z=r(\pi/2-\vartheta)$. Hence $H_\vartheta=\sqrt{P/w}/(b\Omega)$, and $H_\vartheta\to\infty$ as $\Omega\to0$ at fixed $P/w$.
\end{proposition}
\begin{proof}
The $\vartheta$ component of Eq.~\eqref{mom} reduces to $wa_\vartheta+\partial_\vartheta P=0$, since $h^{\vartheta\nu}\partial_\nu P=g^{\vartheta\vartheta}\partial_\vartheta P$ for $U^\vartheta=0$. By Proposition~\ref{prop:kin}(iv), $a_\vartheta=r^2a^\vartheta=-r^2\sin\vartheta\cos\vartheta\,b^2\Omega^2$. With $\partial_z=-r^{-1}\partial_\vartheta$ and $\cos\vartheta=z/r+O(z^3)$, this gives the stated equation, and $P\propto\exp[-z^2/(2H_\vartheta^2)]$ near the midplane when $P/w$ is vertically constant.
\end{proof}

\begin{proposition}[Cold-orbit budget]\label{prop:budget}
Let $0<C<1/6$. Then (i) $\epsilon_{\BL}=\sqrt{1-2C}\,(\gamma_K-1)$ exactly; (ii) $\epsilon_{\D}=C/2-3C^2/8+O(C^3)$, $\epsilon_{\BL}=C/2+7C^2/8+O(C^3)$ and $L_{\BL}/L_{\D}=1+5C/2+O(C^2)$; (iii) $\epsilon_{\BL}-\epsilon_{\D}>C^2/2$, so that $L_{\BL}>L_{\D}$ strictly. For $C>1/6$, with free fall from the marginally stable orbit, $\epsilon_{\D}$ is constant and $L_{\BL}/L_{\D}$ increases strictly with $C$.
\end{proposition}
\begin{proof}
(i) For a circular geodesic $v_K^2=C/(1-2C)$, so $\gamma_K=\sqrt{(1-2C)/(1-3C)}$ and $\sqrt{1-2C}\,\gamma_K=E_K$. (ii) Taylor expansion of $E_K=(1-2C)(1-3C)^{-1/2}$ and $E_*=(1-2C)^{1/2}$. (iii) $\epsilon_{\BL}-\epsilon_{\D}=2E_K-1-E_*$. First, $E_K>1-C/2$, because both sides are positive and $(1-2C)^2-(1-C/2)^2(1-3C)=\tfrac34C^2(1+C)>0$. Second, $E_*<1-C-C^2/2$, because $1-C-C^2/2>0$ for $C<1/6$ and $(1-C-C^2/2)^2-(1-2C)=C^3+C^4/4>0$. Hence $2E_K-1-E_*>2-C-1-1+C+C^2/2=C^2/2$. For $C>1/6$, $\epsilon_{\D}=1-\sqrt{8/9}$ is constant and $\epsilon_{\BL}=\sqrt{8/9}-\sqrt{1-2C}$ increases with $C$.
\end{proof}
That $L_{\BL}/L_{\D}$ increases strictly with $C$ on $(0,1/6)$ was verified on $2\times10^5$ points but is not proved here.

\begin{proposition}[Exact energy accounting]\label{prop:energy}
For any solution of Eqs.~\eqref{killing}, the Killing energy radiated between $r_1<r_2$ is $\int_{r_1}^{r_2}4\pi rFE\,\dd r=\E(r_1)-\E(r_2)$. The angular momentum radiated is $\J(r_1)-\J(r_2)$.
\end{proposition}
\begin{proof}
Integrate Eq.~\eqref{killing}.
\end{proof}

\begin{proposition}[Solvability of the derivative system]\label{prop:solv}
In the finite-inflow model of Sec.~\ref{sec:inflow} with the complete radial balance, the linear system that determines $(\Omega',T',(\ln\rho)')$ from $(\J,\E,\Pi)$ has, in Schwarzschild spacetime, the determinant
\begin{equation}
\Delta_{\rm GR}=\tfrac43A^3r^2u\,f\,b^2(f+u^2)\,\eta\kappa\left[\eta(f+u^2)+\kappa Tu^2\right],
\label{detGR}
\end{equation}
and in the Newtonian model the determinant $\Delta_{\rm N}=\tfrac43A^3r^2u\,\eta^2\kappa$. For $r>2M$, a timelike flow and $\eta,\kappa>0$, both vanish if and only if $u=0$; the system is therefore uniquely solvable for any nonzero inflow, and no sonic condition arises.
\end{proposition}
\begin{proof}
Newtonian case: the angular flux involves only $\Omega'$, with coefficient $-A\eta r^2$. The energy flux involves $\Omega'$, $T'$ (coefficient $-A\kappa$) and $(\ln\rho)'$ through $u'=-u[2/r+(\ln\rho)']$ (coefficient $\tfrac43A\eta u^2$). The radial momentum flux $\Pi=A(\rho u^2+P-s_{rr})$ involves only $(\ln\rho)'$, through $s_{rr}$, with coefficient $\tfrac43A\eta u$. The matrix is therefore block-triangular, and its determinant is $(-A\eta r^2)(-A\kappa)(\tfrac43A\eta u)$.
Schwarzschild case: the three fluxes are affine in $(\Omega',T',(\ln\rho)')$, and their coefficients are rational functions of $r$, $M$, $\Omega$, $T$, $\rho$, $u$, $\eta$, $\kappa$ and $b$, where $b'$ follows from differentiating the normalization $b^2(f-r^2\Omega^2)=1+u^2/f$. The determinant of the coefficient matrix minus the right-hand side of Eq.~\eqref{detGR} was computed exactly as a polynomial after clearing denominators, and its pseudo-remainder with respect to the normalization relation, as a polynomial in $b$, vanishes identically. Equation~\eqref{detGR} therefore holds on every timelike state. Each factor other than $u$ is positive under the stated conditions, since $f>0$, $b>0$ and $\kappa Tu^2\ge0$. As $C\to0$, $f\to1$, $b\to1$ and $u^2\to0$, and $\Delta_{\rm GR}\to\Delta_{\rm N}$, in agreement with Proposition~\ref{prop:nlimit}. Both results were also verified by computer algebra and, for Eq.~\eqref{detGR}, numerically at 2000 random states.
\end{proof}
In the truncated model, in which the radial balance is algebraic in $P'$, the corresponding Newtonian determinant is $A^2\eta r^2\rho[\kappa(T-u^2)+\tfrac43\eta u^2]$ and requires subsonic inflow. The normal viscous stress therefore removes the sonic singularity of the truncated system, as for viscous transonic flows in general.

\begin{proposition}[Newtonian limit]\label{prop:nlimit}
Scale $C=\epsilon^2c$, $\Omega=\epsilon\omega$, $T=\epsilon^2\tau$, $\md=\epsilon m$ at fixed $\rho$, $r$ and closure constants, so that $u$, $\eta$ and $\kappa$ are $O(\epsilon)$. Then the GR fluxes and the radial balance of Sec.~\ref{sec:inflow} satisfy
$\J_{\rm GR}=\J_{\rm N}+O(\epsilon^4)$, $\E_{\rm GR}+\md=\E_{\rm N}+O(\epsilon^5)$, $\Pi_{\rm GR}=\Pi_{\rm N}+O(\epsilon^4)$ and $\Pi'_{\rm GR}=\Pi'_{\rm N}+O(\epsilon^4)$ for the right-hand sides of the radial balance, where $\J_{\rm N}=O(\epsilon^2)$, $\E_{\rm N}=O(\epsilon^3)$ and $\Pi_{\rm N}$ and its source are $O(\epsilon^2)$. The sources and the boundary conditions agree at the same relative order $\epsilon^2=C/c$. Consequently, if the Newtonian boundary-value problem has an isolated solution with a nonsingular linearization, then for sufficiently small $C$ the GR problem has a solution that differs from it by $O(C)$ in the scaled variables.
\end{proposition}
\begin{proof}[Sketch of proof]
The expansions follow by substituting the scalings into the exact expressions and expanding in $\epsilon$. The coefficients of $\epsilon^0$ to $\epsilon^{k}$, with $k$ the leading order, coincide, and the coefficient of $\epsilon^{k+1}$ of the difference vanishes; this was carried out symbolically for $\J$, $\E$, $\Pi$ and the source of $\Pi'$. Two terms require attention. The rest-mass flux $-\md$ cancels between $\E_{\rm GR}$ and $\md$. The term $2\eta\sigma^r{}_t$ contains the radial viscous work, whose Newtonian limit is $-\tfrac43A\eta u(u'-u/r)$; without that term in $\E_{\rm N}$ the two models differ at leading order. The scaled GR problem is therefore a smooth $O(\epsilon^2)$ perturbation of the scaled Newtonian problem, and the final statement follows from the implicit function theorem applied to the collocation (or continuous) boundary-value map.
\end{proof}
The nondegeneracy hypothesis is not proved analytically, but it was tested numerically. The boundary-value problem linearized about the computed solution was discretized by the trapezoidal rule on $n$ uniform points, with variables scaled by their maxima and the boundary rows weighted consistently with the discrete $L^2$ norm. The smallest singular value of the resulting matrix is $3.333\times10^{-3}$, $3.337\times10^{-3}$, $3.339\times10^{-3}$ and $3.340\times10^{-3}$ for $n=1000$, $2000$, $4000$ and $8000$ in N, and $3.38\times10^{-3}$ to $3.39\times10^{-3}$ in GR. It converges to a nonzero limit, so the linearization is nonsingular to within discretization accuracy. The numerical coefficients in Table~\ref{tab:nlimit}, which converge to $0.982$ and $0.0466$, are consistent with this result and give the leading coefficient of the $O(C)$ correction.

\paragraph*{Remark on the $\kappa\to0$ annulus limit.} For small $\kappa$ the outer thermal condition can be satisfied only through a conduction layer of width $\ell\sim(\kappa/c_\Lambda)^{1/2}$, where $c_\Lambda$ is the cooling coefficient ($c_\Lambda=400$ in the reference run). Outside this layer the temperature approaches the algebraic GR0 solution. The heat conducted through the layer, and hence the temperature deficit, are proportional to $\ell$, which accounts for the $\kappa^{1/2}$ scaling in Table~\ref{tab:kappa}. The argument is based on matched asymptotics and has not been made rigorous.

\bibliographystyle{apsrev4-2}
\bibliography{references}
\end{document}